\documentclass[11pt,letterpaper]{article}
\usepackage[letterpaper,textwidth=6.55in,top=.95in,bottom=.95in,headheight=14pt,headsep=15pt]{geometry}
\usepackage[T1]{fontenc}
\usepackage{lmodern}
\usepackage{amsmath,amssymb,amsthm,microtype,booktabs,fancyhdr,xcolor}
\usepackage{tikz}
\usetikzlibrary{arrows.meta}
\definecolor{ink}{HTML}{18344B}
\definecolor{accent}{HTML}{08635E}
\definecolor{redleaf}{HTML}{A43C28}
\definecolor{blueleaf}{HTML}{165A98}
\usepackage[colorlinks=true,allcolors=accent,bookmarksnumbered=true,
  pdfauthor={Yaqiao Li},pdftitle={A superpolynomial lower bound for read-r branching programs solving tree evaluation}]{hyperref}
\AtBeginDocument{%
  \setlength{\abovedisplayskip}{9pt plus 2pt minus 4pt}%
  \setlength{\belowdisplayskip}{9pt plus 2pt minus 4pt}}
\newtheorem{theorem}{Theorem}
\newtheorem{lemma}[theorem]{Lemma}
\newcommand{\F}{\mathbb{F}}
\newcommand{\E}{\mathbb{E}}
\newcommand{\rk}{\operatorname{rank}}
\newcommand{\sbl}{\operatorname{sbl}}
\newcommand{\TE}{\mathrm{TEP}_{h,k}}
\newcommand{\hh}{\mathrm{H}_2}
\newcommand{\BP}{\mathrm{BP}}
\newcommand{\NBP}{\mathrm{NBP}}
\definecolor{slate}{HTML}{475F70}
\definecolor{lineink}{HTML}{9FB4C0}
\definecolor{wash}{HTML}{EDF4F6}
\newcommand{\redpart}[1]{\textcolor{redleaf}{#1}}
\newcommand{\bluepart}[1]{\textcolor{blueleaf}{#1}}
\newcommand{\rostep}[2]{\par\smallskip\noindent
  \textcolor{accent}{\sffamily\bfseries #1}\enspace\textbf{#2}\enspace\ignorespaces}
\newcommand{\rone}{\textcolor{accent}{\mathbf 1}}
\newcommand{\rzero}{\textcolor{slate}{0}}
\newcommand{\rstar}{\textcolor{slate}{\ast}}
\makeatletter
\newenvironment{rofigure}{\par\medskip\noindent\begin{minipage}{\linewidth}%
  \def\@captype{figure}\centering\small\setlength{\abovecaptionskip}{5pt}}%
  {\end{minipage}\par\medskip}
\makeatother
\tikzset{
 ro/.style={x=1pt,y=-1pt,every node/.style={inner sep=1pt,text=ink,
          font=\fontsize{9.5pt}{11pt}\selectfont\sffamily},line cap=round,line join=round},
 edge/.style={draw=slate,line width=.8pt},
 trunk/.style={draw=accent,line width=1.4pt},
 pathdown/.style={draw=slate,line width=.72pt,dash pattern=on 2pt off 2.5pt},
 mix/.style={draw=ink,fill=white,circle,minimum size=14pt,
             inner sep=0pt,line width=.8pt,font=\footnotesize\sffamily\bfseries},
 selectv/.style={draw=accent,fill=accent!8,circle,text=accent,
             minimum size=19pt,inner sep=0pt,line width=1.05pt,font=\normalsize},
 redtip/.style={draw=redleaf,fill=redleaf!7,text=redleaf,
             rounded corners=2pt,minimum width=21pt,minimum height=14pt,
             line width=.65pt,font=\small},
 bluetip/.style={draw=blueleaf,fill=blueleaf!7,text=blueleaf,
             rounded corners=2pt,minimum width=21pt,minimum height=14pt,
             line width=.65pt,font=\small},
 micro/.style={font=\footnotesize\sffamily,text=slate},
 note/.style={font=\small\sffamily,text=slate},
 tag/.style={font=\footnotesize\sffamily\bfseries,text=accent},
 hair/.style={draw=lineink,line width=.4pt},
}
\newcommand{\puretree}[4]{%
 \begin{scope}[shift={(#1,#2)}]
 \path[draw=#3,fill=#3!8,line width=.75pt] (0,0)--(-14,19)--(14,19)--cycle;
 \node[text=#3,font=\scriptsize\sffamily\bfseries] at (0,13) {#4};
 \end{scope}}

\newcommand{\rankpanel}[1]{%
 \draw[hair] (304,7)--(304,132);
 \node[font=\footnotesize] at (380,14) {#1};
 \draw[hair] (318,49)--(444,49);
 \draw[hair] (354,27)--(354,122);
 \foreach \u/\v/\i in {371/62/1,400/86/2,429/110/3}{
   \node[text=blueleaf] at (\u,37) {\(y_{\i}\)};
   \node[text=accent] at (336,\v) {\(D_{\i}\)};
   \fill[accent!10,rounded corners=2pt] (\u-10,\v-9) rectangle (\u+10,\v+9);
   \node at (\u,\v) {\(\rone\)};
 }
 \foreach \u/\v in {400/62,429/62,429/86}{\node at (\u,\v) {\(\rstar\)};}
 \foreach \u/\v in {371/86,371/110,400/110}{\node at (\u,\v) {\(\rzero\)};}
}
\newcommand{\word}{\mathcal W}
\title{\bfseries A superpolynomial lower bound for read-\(r\)\\[2pt]
       branching programs solving tree evaluation}
\author{Yaqiao Li\\[3pt]
 \normalsize Shenzhen University of Advanced Technology, Shenzhen, China\\
 \normalsize\href{mailto:liyaqiao@suat-sz.edu.cn}{\texttt{liyaqiao@suat-sz.edu.cn}}}
\date{}
\begin{document}
\maketitle

\begin{abstract}
We prove that every syntactic read-\(r\) branching program solving the tree evaluation problem (TEP) with alphabet size \(k\) and height \(h\) requires size at least \(k^{\Omega_r(h)}\). In fact, the lower bound holds even for nondeterministic branching programs making at most \(rn\) leaf queries on every path, where \(n=2^h\) is the number of leaves, with no restriction on queries to internal nodes.

We first give an alternative proof of the read-once branching program lower bound and then generalize its proof strategy to read-\(r\) branching programs. Both proofs begin by fixing the internal matrices of TEP so that the resulting function is a quadratic function of the leaf variables, with coefficients determined by the tree structure. We then establish certain combinatorial properties of the tree induced by the query order of the branching program. These properties imply high rank of the cross-coefficient matrix of the quadratic function, which in turn yields the desired branching program size lower bounds. The generalization to repeated reads requires substantially new arguments, particularly a combinatorial lemma relating the order of queries to the structure of the underlying binary tree.
\end{abstract}

\section{Introduction}\label{sec:intro}

The tree evaluation problem (TEP) was introduced by Cook, McKenzie,
Wehr, Braverman and Santhanam~\cite{cook} in the study of space lower
bounds. A depth-first traversal reads each leaf once. While evaluating
a right subtree it remembers the value of the left subtree, for a
total of \(O(h\log k)\) bits. How much space can a branching program
save by returning to the leaves? We show that a constant number of
queries per leaf \emph{on average along a path} still requires
\(\Omega(h\log k)\) bits.

The restriction on leaf queries matters. For a binary encoding of
length \(N_{\rm bit}\), Cook and Mertz~\cite{cm} gave an algorithm using
\(O(\log N_{\rm bit}\log\log N_{\rm bit})\) space.
Goldreich~\cite{goldreich} describes a further saving by a factor of
order \(\log\log\log N_{\rm bit}\), crediting an earlier observation of
Stoeckl. When \(h\) and \(\log k\) are comparable, depth-first evaluation
uses order \(\log^2 N_{\rm bit}\) bits. Our result shows that saving
an unbounded factor in space requires an unbounded average number of
visits to the leaves on some path.

\subsection{The tree evaluation problem}\label{sec:model}

Let \(h\ge1\), \(k\ge2\), and \([k]=\{1,\ldots,k\}\). Fix a complete
binary tree of height \(h\) with \(n=2^h\) leaves numbered from \(1\)
to \(n\) from left to right. Height counts edges, so \(h\) corresponds
to \(h+1\) levels in~\cite{cook,in,lm}. The root has depth zero.
All logarithms are base two.

The input to \(\TE\) consists of a value \(x_i\in[k]\) at each leaf \(i\)
and a matrix \(T_v\in[k]^{k\times k}\) at each internal node \(v\).
Evaluate the tree from the leaves up. When the left and right children
of \(v\) have values \(a,b\), respectively, \(v\) takes the value \(T_v[a,b]\).
The output is the root value. Thus
\[
       \TE:[k]^N\longrightarrow[k],
       \qquad N=n+(n-1)k^2 .
\]
Each leaf value and each matrix entry is one input variable.
The corresponding binary input length is
\(N_{\rm bit}=N\lceil\log k\rceil\). Figure~\ref{fig:example}
shows an example with \(h=k=2\).

\begin{rofigure}
\begin{tikzpicture}[ro,
  proofresult/.style={circle,draw=accent,line width=1pt,fill=accent!7,
                 text=accent,minimum size=18pt,font=\normalsize\bfseries},
  given/.style={rounded corners=1pt,draw=slate,fill=white,minimum size=17pt,
                text=ink,font=\normalsize}]
 \draw[edge] (9,84)--(29,48)--(49,84) (96,84)--(116,48)--(136,84);
 \draw[trunk] (29,48)--(72.5,12)--(116,48);
 \node[proofresult] at (72.5,12) {1};
 \node[proofresult] at (29,48) {1};
 \node[proofresult] at (116,48) {2};
 \node[anchor=west,micro] at (85,11) {root};
 \node[anchor=east] at (16,48) {\(L\)};
 \node[anchor=west] at (129,48) {\(R\)};
 \foreach \x/\num/\idx in {9/1/1,49/2/2,96/2/3,136/1/4}{
  \node[given] at (\x,84) {\num};
  \node[micro] at (\x,103) {\(x_{\idx}\)};
 }
 \draw[hair] (165,0)--(165,110);
 \node[tag,anchor=west] at (181,7) {Input matrices};
 \node[anchor=west,font=\small] at (181,33) {
  \(T_L=\begin{pmatrix}2&\rone\\1&2\end{pmatrix}\quad
    T_R=\begin{pmatrix}1&1\\\textcolor{accent}{\mathbf{2}}&1\end{pmatrix}
    \quad T_{\rm root}=\begin{pmatrix}2&\rone\\2&2\end{pmatrix}\)};
 \node[tag,anchor=west] at (181,64) {Evaluation};
 \node[anchor=west,font=\small] at (181,83) {
       \(T_L[1,2]=1,\qquad T_R[2,1]=2\)};
 \node[anchor=west,font=\small] at (181,102) {
       \(T_{\rm root}[1,2]=\rone\)};
\end{tikzpicture}
\caption{An input to \(\mathrm{TEP}_{2,2}\). The four leaf values
in squares and the twelve matrix entries are the sixteen input
variables. The circles show the computed values. Each matrix lookup
uses the row given by the left child and the column given by the
right child.}\label{fig:example}
\end{rofigure}

\subsection{Branching programs and the main result}\label{sec:bp}

A branching program (BP) is a directed acyclic graph with a source
and output sinks. Each query state asks for the value of one input
variable. An outgoing edge is labeled by a possible answer. The size
\(S\) is the number of states, including sinks.

A deterministic BP has one outgoing edge for each possible answer.
On an input to \(\TE\) it must reach the sink labeled by the value
of the root. For nondeterministic BPs we use the Boolean version of
TEP from Cook et al.~\cite{cook}, which asks whether the root has value
\(1\). Several edges may carry the same answer. An input is accepted
if some path to the accepting sink is consistent with the input.
A lower bound for this question also applies to computing the root
value, since a deterministic BP can simply accept at sink \(1\)
and reject at every other sink.

A BP is \emph{syntactic read-\(r\)} if every variable is queried at most
\(r\) times on every source-to-sink path, including paths whose answers
are inconsistent. A semantic restriction counts only paths consistent
with an input. We write \(\BP_1(\TE)\) for the minimum size of a
deterministic syntactic read-once BP computing \(\TE\), and
\(\NBP^{\mathrm{syn}}_r(\TE)\) for the minimum size of a syntactic
read-\(r\) nondeterministic BP for the Boolean version.

\begin{theorem}[Main theorem]\label{thm:main}
Let \(r\ge1\) be an integer. Suppose a nondeterministic branching
program of size \(S\) deciding whether \(\TE\) has value \(1\) makes
at most \(rn\) leaf queries
on every source-to-sink path, counting repetitions. Queries to matrix
entries are unrestricted. There is an absolute constant \(c>0\) such that
\begin{equation}\label{eq:main}
 \log S\ \ge\ c\left(h+\log k+\frac{h\log k}{r^2 2^r}\right).
\end{equation}
In particular, for every fixed \(r\ge1\),
\[
       \mathrm{NBP}^{\mathrm{syn}}_r(\mathrm{TEP}_{h,k})
            \ \ge\ k^{\Omega_r(h)} .
\]
\end{theorem}

A syntactic read-\(r\) BP makes at most \(r\) queries to each of the \(n\)
leaves. The theorem allows any distribution of the \(rn\) leaf queries.
Since \(N\) includes the matrix entries, an \(O(N)\) bound on total queries
alone would allow \(\Theta(k^2)\) queries per leaf on average.

When \(h\asymp\log k\), the lower bound is \(2^{\Omega_r(\log^2 N)}\)
for fixed \(r\), and remains superpolynomial whenever
\(r^2 2^r=o(\log N)\). Depth-first evaluation uses \(k^{O(h)}\) states,
so for fixed \(r\) the exponent is tight up to a constant factor.

\subsection{Related work and contributions}\label{sec:context}

\paragraph{Lower bounds for tree evaluation.}
Cook et al.~\cite{cook} proved tight deterministic bounds for
\emph{thrifty} programs, which access a matrix only at the actual pair
of child values. Here the program may inspect any entries.
Iwama and Nagao~\cite[Theorem 8]{in} counted states at the last leaf
query to prove a deterministic read-once lower bound for TEP. Their
bound of \(k^{h+1}\) in our height convention is sharper in the
exponent for the large prime \(k\) used in their proof.
Edmonds, Medabalimi and Pitassi~\cite[Theorem 3]{emp} proved a
semantic nondeterministic read-once lower bound for a fixed composition
on a ternary tree. Li and McKenzie~\cite[\S\S4 and 8]{lm} asked for
a proof for binary trees that might extend to repeated queries.
We give such a proof by fixing the input matrices.

\paragraph{Cuts, intervals and rank.}
The read-once argument follows the cut method of Simon and
Szegedy~\cite{ss}. For repeated reads, Borodin, Razborov and
Smolensky~\cite{brs} developed lower bounds for syntactic
nondeterministic branching programs by splitting paths into pieces
and bounding the sets of inputs they recognize. The separation of
two alphabets in a word by a small number of intervals is related
to the meanders of Alon and Maass~\cite{am}. Razgon~\cite[Definitions
1--2]{raz} uses matching width over such separated sets.
Our argument uses the four-point calculation of~\cite{brs,bjs} to
turn a rank bound into a rectangle bound.

\paragraph{From read restrictions to time bounds.}
Time--space lower bounds without a per-variable read bound are known
for several functions and models~\cite{bjs,ajtai,bssv,jukna}.
Beame, Jayram and Saks~\cite{bjs} analyze rectangles after fixing
outside variables and cover a portion of the accepting inputs.
For TEP even the split into the two halves of the tree has rank at
most one in our construction. We must find sets of leaves in a
particular arrangement at many depths and quantify how often the
same sets work for different computations.

\subsection{Proof overview}\label{sec:overview}

Both proofs begin by fixing the internal matrices of \(\TE\) so that
the question whether the root has value \(1\) becomes a quadratic
function of the leaves. Only the choice of coefficients differs.

For \(k\ge4\), put \(d=\lfloor\log k\rfloor-1\) and \(q=2^d\).
Restrict the leaf values to \(2q\) labels, identified with pairs
\((z_i,a_i)\in D=\F_q\times\F_2\). Let \(\ell(i,j)\) be the depth of
the lowest common ancestor of leaves \(i,j\), and fix a nonzero
\(\F_2\)-linear map \(\pi:\F_q\to\F_2\). Given a coefficient
\(c_j\in\F_q\) for each internal depth \(j\), the construction in
Section~\ref{sec:table} gives the following restriction.
\begin{equation}\label{eq:hard}
   g(z,a)=\sum_{i=1}^{n}a_i+
       \sum_{1\le i<j\le n}\pi\!\left(c_{\ell(i,j)}z_i z_j\right)
       \qquad\text{over }\F_2 .
\end{equation}
Each pair of leaves contributes once, at its lowest common ancestor.
The two choices of coefficients reflect which depths we must distinguish.

\smallskip\noindent
\textbf{Read once.} Take \(c_j=j\bmod 2\), giving \(0,1,0,1,\ldots\).
The rank argument compares consecutive depths, so these two values suffice.

\smallskip\noindent
\textbf{Repeated reads.} List the elements of \(\F_q\) as
\(\lambda_0,\ldots,\lambda_{q-1}\) and take \(c_j=\lambda_{j\bmod q}\).
The selected depths may all be even, in which case the read-once
choice would give only zeros. Cycling through \(\F_q\) ensures that
two distinct depths with equal coefficients are at least \(q\) levels apart.

For disjoint sets of leaves \(U,V\), the terms of~\eqref{eq:hard}
involving both sets have \emph{cross-coefficient matrix}
\[
     M[U,V]=\big(c_{\ell(i,j)}\big)_{i\in U,\,j\in V}.
\]
Figure~\ref{fig:flow} shows the three steps common to both proofs.
We first find a pattern in the way a computation visits the leaves.
We use this pattern to prove a lower bound \(s\) on the rank of
\(M[U,V]\) over \(\F_q\). The rank then bounds how many inputs
can share a state or a sequence of states.

\begin{rofigure}
\begin{tikzpicture}[x=1pt,y=-1pt,>=Stealth,
 proofcol/.style={font=\small\sffamily\bfseries,align=center},
 proofstep/.style={font=\small\sffamily\bfseries,text=ink,inner sep=0pt},
 proofdetail/.style={text width=209pt,align=center,font=\small,inner sep=0pt},
 proofresult/.style={font=\normalsize,inner sep=0pt},
 proofdown/.style={->,line width=.9pt}]
 \fill[blueleaf!7] (0,-18) rectangle (224,27);
 \fill[accent!8] (228,-18) rectangle (452,27);
 \node[proofcol,text=blueleaf] at (112,-5) {Read once \ \(\cdot\) \S\ref{sec:once}};
 \node[proofcol,text=accent] at (340,-5) {At most \(rn\) leaf queries \ \(\cdot\) \S\S\ref{sec:general}--\ref{sec:cuts}};
 \node[proofresult,text=blueleaf] at (112,13) {\(c_j=j\bmod 2\)};
 \node[proofresult,text=accent] at (340,13) {\(c_j=\lambda_{j\bmod q}\)};
 \draw[hair] (226,55)--(226,104) (226,137)--(226,190) (226,223)--(226,290);
 \foreach \pos/\idx/\head in {
      42/1/{Combinatorial structure on the tree},
     121/2/{Rank of the cross-coefficient matrix},
     207/3/{Branching program size}}{
   \fill[wash] (0,\pos-10) rectangle (452,\pos+10);
   \node[proofstep] at (226,\pos) {\idx\enspace\head};
 }
 \foreach \pos in {121,207}{
   \draw[proofdown,blueleaf] (45,\pos-7)--(45,\pos+7);
   \draw[proofdown,accent] (407,\pos-7)--(407,\pos+7);
 }
 \node[proofdetail] at (112,79)
   {Mark the first \(m=\lfloor n/3\rfloor\) queried leaves red.\\
    The signed binary length of \(m\) forces\\
    many branches or color changes.};
 \node[proofdetail] at (340,79)
   {Color the query word in at most \(2r\) intervals.\\
    Along one path, find sibling subtrees with\\
    dense sets of alternating colors.};
 \node[proofdetail] at (112,152)
   {Row differences give a triangular matrix\\
    for every such red--blue split \(U,V\).};
 \node[proofdetail] at (340,152)
   {Pick one leaf per set, red in \(U\), blue in \(V\).\\
    Column differences give a triangular matrix.};
 \node[proofresult,text=blueleaf] at (112,179) {\(s=\Omega(h)\)};
 \node[proofresult,text=accent] at (340,179) {\(s=\Omega\big(h/(r2^r)\big)\)};
 \node[proofdetail] at (112,246)
   {Each cut state determines one subfunction.\\
    For its split, all subfunctions occur equally\\
    often, and there are at least \(2q^s\) of them.};
 \node[proofdetail] at (340,246)
   {A fraction \(\delta\ge 2^{-O(h)}\) of yes inputs share \(U,V\).\\
    The starting side and at most \(2r-1\) switch\\
    states determine small rectangles.};
 \node[proofresult,text=blueleaf] at (112,281) {\(S\ge 2q^s\)};
 \node[proofresult,text=accent] at (340,281) {\(S^{2r-1}\ge\delta q^s\)};
 \draw[hair] (0,298)--(452,298);
\end{tikzpicture}
\caption{From the quadratic restriction to a size bound. The right
column includes syntactic read-\(r\) BPs. Its rank estimate applies
when \(h\) and \(\log k\) are sufficiently large compared with
\(r2^r\).}\label{fig:flow}
\end{rofigure}

\paragraph{Why the density in Step 1 matters in Step 3.}
On the restricted inputs, a read-once computation splits the leaves
into those already queried and those still to come. We choose the cut size
in advance because \emph{every} split of this size has high rank. With
two reads, a word can list all leaves twice. A cut between the passes
then leaves no leaf exclusive to either side.

Instead, we color consecutive intervals of the word red or blue and
seek leaves whose queries all have one color. The useful sets can
depend on the word. A single high-rank pair for each word would give
no guarantee that many inputs share a pair. The density of the sets
in Step~1 allows us to sample a pair independently of the word and,
by averaging, fix one pair for many inputs. Only then do we count
the states at which the computation switches sides.

\section[The read-once case]{An alternative proof of the read-once lower bound}\label{sec:once}

\begin{theorem}\label{thm:once}
\(\BP_1(\TE)\ge k^{\Omega(h)}\).
\end{theorem}

Imagine stopping a computation just after it has read \(m\) leaves.
The order may depend on the input. We choose \(m\) once and prove that
\emph{every} set of \(m\) leaves forces the program to retain
information about \(\Omega(h)\) independent field elements.

\rostep{1}{Force many changes or branches.}
Color the queried leaves red and the remaining leaves blue.
The nearly balanced cut size \(n/2-1=2^{h-1}-1\) uses just two signed
powers of two. We choose \(m=\lfloor 2^h/3\rfloor\) because it
requires \(\lfloor h/2\rfloor\) such terms. A simple coloring would
give a shorter description of \(m\).

\rostep{2}{Turn changes and branches into independent rows.}
Subtract two red rows to make all entries outside a subtree vanish.
Select one blue column per difference. In the right order, the
differences form a triangular matrix with nonzero diagonal.

\rostep{3}{Count subfunctions.}
The state at the cut determines which leaves are red and the
subfunction on the blue leaves. A split of rank \(s\) gives
\(2q^s\) equally likely subfunctions.

We first verify the restriction~\eqref{eq:hard} and prove the
counting statement. This tells us exactly what rank bound Steps~1
and~2 must supply.

\subsection{A matrix that makes each pair interact once}\label{sec:table}

We now construct the matrices promised in Section~\ref{sec:overview}.
Assume \(h\ge2\) and \(k\ge4\). Call the bit \(a_i\) of a label
\((z_i,a_i)\in D\) a flag. For any choice of coefficients, the matrix
at depth \(j\) acts on these labels by
\[
  (z,a),(z',a')\longmapsto
        \big(z+z',\,a+a'+\pi(c_jzz')\big).
\]
At the root, return \(1\) if the second component is \(1\), and
\(2\) otherwise. Fill unused entries arbitrarily. In the read-once
proof we take \(c_j=j\bmod 2\).

\begin{rofigure}
\begin{tikzpicture}[ro]
 \draw[edge] (15,62)--(46,36)--(77,62) (101,62)--(132,36)--(163,62);
 \draw[trunk] (46,36)--(89,7)--(132,36);
 \foreach \pos/\idx in {15/1,77/2,101/3,163/4}{
   \fill[ink] (\pos,62) circle (2.25pt);
   \node[below] at (\pos,65) {\(z_{\idx}\)};
 }
 \node[selectv,minimum size=14pt] at (89,7) {\(v\)};
 \node[anchor=west,micro] at (103,5) {depth \(j\)};
 \foreach \pos in {46,132} {\fill[ink] (\pos,36) circle (2.5pt);}
 \node[micro,anchor=east] at (36,30) {\(z_1+z_2\)};
 \node[micro,anchor=west] at (142,30) {\(z_3+z_4\)};
 \draw[hair] (191,0)--(191,77);
 \node[tag,anchor=west] at (210,8) {Pairs first joined at \(v\)};
 \node[anchor=west] at (210,28) {\(\pi\big(c_j(z_1+z_2)(z_3+z_4)\big)\)};
 \node[note,anchor=west] at (210,48) {Every pair with one leaf on each side};
 \node[note,anchor=west] at (210,62) {occurs once in this product.};
\end{tikzpicture}
\caption{The first coordinate is a subtree sum. The product at \(v\)
includes the four cross pairs. The two within-child pairs were handled
one level lower.}\label{fig:sum}
\end{rofigure}

\noindent The first coordinate returned by a subtree is the sum of
its \(z_i\)'s. Multiplying the two child sums at a node includes
exactly the pairs with one leaf in each child, as in
Figure~\ref{fig:sum}. A pair \(i,j\) therefore contributes at exactly
one node, its lowest common ancestor, with coefficient
\(c_{\ell(i,j)}\). Adding the two child flags at each step carries
every such contribution and every leaf flag to the root. By linearity
of \(\pi\) the resulting bit is precisely \(g\) in~\eqref{eq:hard}.
Thus accepting only at sink \(1\) gives a BP for \(g\) of the same size.

Flipping any one \(a_i\) flips the answer, so \(g\) is balanced.
A computation that skips leaf \(i\) would give the same answer after
\(a_i\) is flipped. Consequently a deterministic BP must read every
leaf on every input in \(D^n\).

For all choices of \(c_0,\ldots,c_{h-1}\) we use the notation
\(M_{ij}=c_{\ell(i,j)}\) for \(i\ne j\) and \(M_{ii}=0\).
This is a coefficient matrix indexed by leaves. The much larger
communication matrix for a split is indexed by assignments.

\subsection{From the rank of a cut to the number of states}\label{sec:cutrank}

Fix a set \(A\) of \(m\) leaves, \(0<m<n\), and put \(B=\overline A\).
The rows of the following matrix correspond to the \redpart{red leaves in \(A\)}
and its columns to the \bluepart{blue leaves in \(B\)}.
\[
       M_A=M[A,B]=(c_{\ell(i,j)})_{i\in A,\,j\in B},
       \qquad s_A=\rk_{\F_q} M_A .
\]
Fixing the red leaves to \(\alpha=(z_A,a_A)\) gives a
\emph{subfunction} of \(g\) on the blue leaves. Grouping the terms
of~\eqref{eq:hard} as in~\cite[Lemma 26]{bjs} gives
\[
  g|_{A=\alpha}(z_B,a_B)
   =\underbrace{g_B(z_B,a_B)}_{\text{common to all assignments}}
    +\underbrace{\pi\big((M_A^{\mathsf T}z_A)^{\mathsf T}z_B\big)}_
                {\text{linear form on the blue side}}
    +\underbrace{b_\alpha}_{\text{one bit}} .
\]
Here \(g_B\) collects terms internal to \(B\), and \(b_\alpha\) collects
those internal to \(A\).

\paragraph{All subfunctions for a fixed split are equally likely.}
Distinct coefficient vectors define distinct linear forms. Indeed, for
any nonzero \(u\in\F_q\) one can choose \(v\) with \(\pi(uv)=1\), since
multiplication by \(u\) is a bijection. Under uniform labels in \(D^A\),
the vector \(M_A^{\mathsf T}z_A\) is uniform on an image of size
\(q^{s_A}\). Even with \(z_A\) fixed, a single red flag makes \(b_\alpha\)
a fair bit. Thus there are exactly \(2q^{s_A}\) distinct subfunctions,
all of the same multiplicity. For each such subfunction \(p\),
\begin{equation}\label{eq:subfunction}
 \Pr_{\alpha\in D^A}[g|_{A=\alpha}=p]=\frac{1}{2q^{s_A}} .
\end{equation}

\paragraph{Why a state determines \(A\).}
Bypass the fixed matrix queries. Stop immediately after the \(m\)-th
leaf query on each computation. Each computation reads every leaf
exactly once. If two computations reach the same state with different
prefix sets \(A,A'\),
take a leaf in \(A\setminus A'\). Joining the first prefix to the
second suffix repeats that leaf. This contradicts syntactic read-once.
This observation lets us count over different orders without guessing
the order or paying for a choice of \(A\).

\paragraph{Counting states.}
Every assignment to \(A\) reaching a given cut state reaches it for
all choices on \(B\). The continuation therefore determines a single
subfunction on \(B\).
Hence~\eqref{eq:subfunction} bounds the fraction of inputs in \(D^n\)
reaching that state by \(1/(2q^{s_A})\), even though different states
can have different \(A\)'s. This is the Simon--Szegedy cut
argument~\cite[Theorem 2.1]{ss}, also used in~\cite[Proposition 14 and
the proof of Theorem 15]{lm}. Summing over the cut states gives
\begin{equation}\label{eq:onecut}
             S\ \ge\ 2q^{\min_{|A|=m}s_A}.
\end{equation}

\paragraph{The remaining question.}
If \(A\) is exactly the left half of the tree, all cross pairs meet at
the root and \(s_A\le1\). What happens when we stop after one third of the leaves?

\smallskip
\noindent\textbf{Example.}
For \(h=6\), color the first 21 of the 64 leaves red. Restrict to rows
\(\redpart{1,17,21}\) and columns \(\bluepart{25,23,22}\).
The depths and the corresponding coefficients are
\[
 \begin{array}{c|ccc}
       &\bluepart{25}&\bluepart{23}&\bluepart{22}\\ \hline
 \redpart{1}&1&1&1\\
 \redpart{17}&2&3&3\\
 \redpart{21}&2&4&5
 \end{array}
 \quad\xrightarrow{\ \bmod\,2\ }\quad
 \begin{pmatrix}
 \rone&1&1\\ 0&\rone&1\\0&0&\rone
 \end{pmatrix}.
\]
The three rows are independent. We need a rank bound for \emph{every} choice of the red leaves.

\begin{lemma}[Rank at every one-third cut]\label{lem:third}
For every \(A\) of size \(m=\lfloor 2^h/3\rfloor\),
\(\lfloor h/2\rfloor\le14s_A+3\). It suffices that
\(c_j\ne c_{j+1}\) at consecutive depths.
\end{lemma}

\subsection{Why one third forces many changes or branches}\label{sec:thirdcount}

\noindent\emph{Proof of Lemma~\ref{lem:third}, first step.}
Call a subtree \emph{pure} if all its leaves have the same color.
The vertices with both colors below them form a rooted tree, the
\emph{mixed tree}. A mixed vertex is \emph{terminal}, \emph{unary}
or \emph{branching} according as it has zero, one or two mixed children.
Color each unary vertex by its pure child (Figure~\ref{fig:types}).

\begin{rofigure}
\begin{tikzpicture}[ro]
 \foreach \u/\titletext/\str in {0/Terminal/No mixed children,148/Unary/One mixed child,296/Branching/Two mixed children}{
   \begin{scope}[shift={(\u,0)}]
     \node[tag] at (71,5) {\titletext};
     \draw[edge] (45,46)--(71,23)--(97,46);
     \node[mix] at (71,23) {M};
     \node[micro] at (71,79) {\str};
   \end{scope}}
 \puretree{45}{46}{redleaf}{R}
 \puretree{97}{46}{blueleaf}{B}
 \puretree{193}{46}{redleaf}{R}
 \foreach \u in {245,341,393}{
    \draw[trunk] (\u,46)--(\u,54);
    \node[mix] at (\u,54) {M};}
 \draw[hair] (145,3)--(145,82) (293,3)--(293,82);
\end{tikzpicture}
\caption{Circles are mixed vertices. Triangles represent entire pure subtrees.
A unary vertex takes the color of its pure child, red in the middle panel.}
\label{fig:types}
\end{rofigure}

\noindent\textbf{What a simple coloring would imply.}
Let \(\tau\) count terminals and \(\chi\) count edges joining unary vertices
of different colors. Write \(\sbl(m)\) for the \emph{signed binary length}
of \(m\), the minimum number of terms \(\pm 2^j\), \(j\ge0\), summing to \(m\).
For \emph{every} nonempty proper set \(A\) of \(m\) red leaves we will prove
\[
   \underbrace{\sbl(m)}_{\text{arithmetic complexity of }m}
   \ \le\ \underbrace{5\tau+2\chi-2}_{\text{structure of the mixed tree}}
   \ \le\ \underbrace{14s_A+3}_{\text{algebraic rank of }M_A}.
\]
\noindent\emph{The essence of the argument is that a simple mixed tree
would provide a short arithmetic description of \(m\).}
We choose \(m\) before seeing \(A\). If \(\sbl(m)\) is large, every
such tree has large \(\tau\) or \(\chi\), forcing large rank.

\smallskip\noindent\textbf{A single chain.}
If \(\tau=1\), the pure children of the unary vertices have sizes
given by successive powers of two. Their colors give the initial bits
of \(m\). The terminal's red child supplies the last one, followed by zeros.

\begin{rofigure}
\begin{tikzpicture}[ro]
 \draw[trunk] (96,8)--(70,32)--(96,56)--(70,80)--(96,104)--(70,128);
 \foreach \u/\v/\sizeval in {96/8/32,96/56/8,96/104/2}{
   \begin{scope}[shift={(\u,\v)}]
    \draw[edge] (0,0)--(34,15);
    \puretree{34}{15}{blueleaf}{B}
    \node[text=blueleaf,anchor=west] at (51,26) {\(\sizeval\)};
    \node[mix,draw=blueleaf,fill=blueleaf!8,text=blueleaf] at (0,0) {M};
   \end{scope}}
 \foreach \v/\sizeval in {32/16,80/4}{
   \begin{scope}[shift={(70,\v)}]
    \draw[edge] (0,0)--(-34,15);
    \puretree{-34}{15}{redleaf}{R}
    \node[text=redleaf,anchor=east] at (-51,26) {\(\sizeval\)};
    \node[mix,draw=redleaf,fill=redleaf!8,text=redleaf] at (0,0) {M};
   \end{scope}}
 \draw[edge] (47,151)--(70,128)--(93,151);
 \node[mix] at (70,128) {M};
 \node[redtip] at (47,151) {\(1\)};
 \node[bluetip] at (93,151) {\(1\)};
 \draw[hair] (181,2)--(181,157);
 \node[tag,anchor=west] at (201,13) {First 21 of 64 leaves colored red};
 \node[note,anchor=west] at (201,37) {Weight};
 \node[note,anchor=west] at (201,60) {Digit};
 \foreach \u/\w/\digit/\col in {264/32/0/blueleaf,295/16/1/redleaf,326/8/0/blueleaf,357/4/1/redleaf,388/2/0/blueleaf,419/1/1/redleaf}{
   \node at (\u,37) {\(\w\)};
   \node[text=\col,font=\normalsize\bfseries] at (\u,60) {\digit};
 }
 \draw[hair] (200,48)--(433,48);
 \node[anchor=west] at (201,88) {\(21=\redpart{16}+\redpart{4}+\redpart{1}=(010101)_2\)};
 \node[note,anchor=west] at (201,114) {Five unary vertices give four changes.};
 \node[note,anchor=west] at (201,130) {The terminal contributes one red leaf.};
 \node[anchor=west,text=accent] at (201,150) {\(\chi=4,\quad \tau=1\)};
\end{tikzpicture}
\caption{The numbers count leaves. A blue side subtree contributes a zero
digit. At the last level the terminal has one leaf of each color.}
\label{fig:bits}
\end{rofigure}

\noindent\textbf{An arbitrary mixed tree.}
Each terminal contributes one power of two. Each red run on a unary
chain contributes consecutive powers, hence at most two signed terms,
as in \(16+8+4=32-4\). These contributions count each red leaf once.
With \(u\) unary and \(\beta\) branching vertices, counting edges gives
\(u+2\beta=\tau+u+\beta-1\), so \(\beta=\tau-1\). Each maximal unary chain ends just above
a distinct terminal or branching vertex. Thus there are at most \(2\tau-1\)
chains. Splitting them at the \(\chi\) changes gives at most \(\chi+2\tau-1\)
runs in total. Allowing two terms for every run, including blue runs, gives
\begin{equation}\label{eq:runs}
     \sbl(m)\le \tau+2(\chi+2\tau-1)=5\tau+2\chi-2 .
\end{equation}

\noindent\textbf{Why this \(m\)?}
The number of runs of ones in the binary expansion is at most
\(\sbl(m)\)~\cite[Lemma 9]{hy}. Indeed, adding \(2^j\) changes the number of
runs by at most one, since a carry clears consecutive ones and sets the
next zero. Reverse this for subtraction, adding positive terms first.
The first \(h\) digits after the point in \(1/3=(0.010101\ldots)_2\)
give \(\lfloor h/2\rfloor\) isolated ones. Each is itself a power of two,
so \(\sbl(\lfloor2^h/3\rfloor)=\lfloor h/2\rfloor\).

\subsection{From color changes and branches to independent rows}\label{sec:thirdrank}

\noindent\emph{Proof of Lemma~\ref{lem:third}, second step.}
For two red leaves \(x,x'\) below a vertex \(v\), form the row difference
\[
      D_v=M_A[x,*]-M_A[x',*].
\]
If a blue leaf \(y\) is outside the subtree of \(v\), then \(x,x'\)
have the same lowest common ancestor with \(y\). Thus \(D_v[y]=0\).
Inside the subtree we seek a blue leaf \(y_v\) for which the two ancestors
have depths \(j,j+1\). Then \(D_v[y_v]\ne0\), and for the parity
coefficients \(D_v[y_v]=1\).

\paragraph{The triangularity test.}
Order the selected vertices \(v_1,\ldots,v_p\) from shallow to deep,
breaking ties arbitrarily. Write \(D_i=D_{v_i}\) and \(y_i=y_{v_i}\).
If each \(y_i\) lies outside every later selected subtree, then
\(D_j[y_i]=0\) for \(j>i\). The resulting upper triangular matrix
has rank \(p\), so the original matrix has rank at least \(p\).
We apply this test to two families separately.

\rostep{A}{Unary color changes.}
Select the upper vertex \(v_i\) of each red-to-blue change. Its pure
child supplies \(x_i\). The next vertex \(w_i\) has a pure blue child
supplying \(y_i\). Take a red leaf \(x'_i\) from the mixed child of \(w_i\).
Every selected descendant lies in that continuing subtree,
away from \(y_i\) (Figure~\ref{fig:unary}). Transpose \(M_A\) for blue-to-red changes. The larger family
has at least \(\chi/2\) members, so \(\chi\le 2s_A\).

\begin{rofigure}
\begin{tikzpicture}[ro]
 \foreach \u/\v/\i in {39/10/1,109/49/2,179/88/3}{
  \begin{scope}[shift={(\u,\v)}]
   \draw[trunk] (0,0)--(33,19)--(70,39);
   \draw[edge] (0,0)--(-23,19) (33,19)--(12,39);
   \node[selectv] at (0,0) {\(v_{\i}\)};
   \node[mix,minimum size=16pt] at (33,19) {\(w_{\i}\)};
   \node[redtip] at (-23,19) {\(x_{\i}\)};
   \node[bluetip] at (12,39) {\(y_{\i}\)};
  \end{scope}}
 \node[mix] at (249,127) {M};
 \draw[pathdown] (256,127)--(272,127);
 \node[redtip] at (278,127) {\(x'\)};
 \node[micro,anchor=west] at (8,104) {Since \(y_1\) lies outside \(v_2\)'s};
 \node[micro,anchor=west] at (8,117) {subtree, \(D_2[y_1]=0\).};
 \rankpanel{\(D_i=M_A[x_i,*]-M_A[x',*]\)}
\end{tikzpicture}
\caption{Three red-to-blue changes. The two ancestors of the pairs
\((x_i,y_i)\) and \((x',y_i)\) are \(v_i\) and \(w_i\). A common \(x'\)
works for this nested example. Stars denote entries we need not know.}
\label{fig:unary}
\end{rofigure}

\noindent\textcolor{accent}{\sffamily\bfseries B}\enspace
\textbf{Branching vertices.}
For \(\tau\ge2\), assign each terminal to its nearest branching ancestor.
Each ancestor receives at most one terminal per child, so at least
\(\tau/2\) ancestors are selected. Each selected \(v_i\) has a mixed child
\(w_i\) containing just one terminal, possibly \(w_i\) itself.
Take red \(x_i\) and blue \(y_i\) below different children of \(w_i\),
and red \(x'_i\) below the other child of \(v_i\). No branching vertex lies
at or below \(w_i\), so the test applies (Figure~\ref{fig:branch}). Thus \(\tau\le2s_A+1\), including
the case \(\tau=1\).

\begin{rofigure}
\begin{tikzpicture}[ro]
 \foreach \u/\v/\i in {57/10/1,133/42/2,209/74/3}{
  \begin{scope}[shift={(\u,\v)}]
    \draw[edge] (0,0)--(-22,28)--(-41,53) (-22,28)--(-3,53);
    \draw[trunk] (0,0)--(76,32);
    \node[selectv] at (0,0) {\(v_{\i}\)};
    \node[mix,minimum size=16pt] at (-22,28) {\(w_{\i}\)};
    \node[redtip] at (-41,53) {\(x_{\i}\)};
    \node[bluetip] at (-3,53) {\(y_{\i}\)};
  \end{scope}}
 \node[mix] at (285,106) {M};
 \draw[pathdown] (285,113)--(285,123);
 \node[redtip] at (285,130) {\(x'\)};
 \node[micro,anchor=west] at (7,114) {Each \(w_i\) shown here};
 \node[micro,anchor=west] at (7,127) {is itself a terminal.};
 \rankpanel{\(D_i=M_A[x_i,*]-M_A[x',*]\)}
\end{tikzpicture}
\caption{Three selected branches. The ancestors now occur in the reverse
order, \(w_i\) and \(v_i\). In both drawings a box denotes one chosen
leaf in the indicated subtree. Only the mixed vertices needed are shown.}
\label{fig:branch}
\end{rofigure}

\noindent Substituting in~\eqref{eq:runs} gives
\(\sbl(m)\le5(2s_A+1)+4s_A-2=14s_A+3\).
Any \(m\) of signed binary length \(\Omega(h)\) therefore suffices.
Taking \(m=\lfloor2^h/3\rfloor\) proves Lemma~\ref{lem:third}.\hfill\(\square\)

\noindent\textbf{Almost every choice of \(m\) works.}
We chose \(\lfloor 2^h/3\rfloor\) for convenience. Draw \(m\) uniformly from
\(\{0,\ldots,2^h-1\}\) and write it in \(h\) bits, including leading zeros.
Group the bits into \(H=\lfloor h/2\rfloor\) disjoint adjacent pairs,
ignoring any leftover bit. Let \(X\) count the pairs equal to \(\mathtt{10}\).
Each marks the end of a distinct run of ones. The pairs are independent,
so \(X\sim\operatorname{Bin}(H,1/4)\) and the Chernoff bound gives
\(\Pr[X<H/8]\le e^{-H/32}\).
Thus with probability at least \(1-2^{-\Omega(h)}\), the expansion has
at least \(H/8\) runs of ones, so \(\sbl(m)\ge H/8\) and
\(s_A=\Omega(h)\) for \emph{every} \(A\) of that size. Only \(m\) is random.

\begin{proof}[Conclusion of Theorem~\ref{thm:once}]
Combining~\eqref{eq:onecut} with Lemma~\ref{lem:third} gives
\(S\ge q^{\Omega(h)}=k^{\Omega(h)}\) for sufficiently large \(h\)
and \(k\ge4\). For bounded \(h\) or \(k\), the \(n\) leaf values
and the \(k^2\) entries of the root matrix are all essential,
so \(S\ge n+k^2\) suffices.
\end{proof}

\paragraph{Relation to tree isoperimetry.}
Hrube\v{s} and Yehudayoff~\cite[\S\S1.2, 1.4 and Lemma 9]{hy} study
quadratic functions on graph edges. For a full binary tree they use
alternating binary digits and signed powers of two to bound the edge
boundary of a partition of \emph{all vertices}. Lemma~\ref{lem:third}
partitions only the leaves. To obtain rank from this count, we use
unary color changes and branches to form triangular matrices of row
differences for the lowest common ancestor coefficients.
With repeated queries we will need sets of leaves that can be
separated at several cuts. We will also change the coefficients
to distinguish depths that need not be consecutive.

\section[From rank to size]{A general lower bound from separated sets of queries}\label{sec:general}

With repeated queries, two paths reaching the same state may have read
different sets of leaves. Even if we knew both sets, either suffix
might read some of the same leaves again. The following replacement
for~\eqref{eq:onecut} separates the choice of variables from the choice
of states. We first explain what rank tells us about a set of
accepting inputs.

\subsection{From rank to rectangles}

Let \(U,V\) be disjoint nonempty sets of leaves and fix all other
leaf values. A \emph{rectangle} is a set of assignments of the form
\(X\times Y\), with \(X\subseteq D^U\) and \(Y\subseteq D^V\).
It is monochromatic if \(g\) is constant on it. We will use the
following bound for the value \(1\).

\begin{lemma}[Rank and rectangle size]\label{lem:area}
Let \(U,V\) be disjoint nonempty sets of leaves and put
\(s=\rk_{\F_q}M[U,V]\). Fix the remaining labels arbitrarily.
Every monochromatic rectangle of~\eqref{eq:hard} in this slice has
density at most \(1/(4q^s)\) among all assignments to \(U,V\), and
at most \(1/(2q^s)\) among those of its color.
\end{lemma}
\begin{proof}
The restricted expression has the form
\[
  g_U(x)+g_V(y)+\pi(z_U^{\mathsf T}M[U,V]z_V).
\]
Here \(x,y\) include the flags. The functions \(g_U,g_V\) absorb all
terms involving fixed labels. Reducing the field matrix to an identity
block of size \(s\) shows that the last term has binary bilinear rank
\(ds\), since \(d=\log q\) and each pairing \(\pi(uv)\) is nondegenerate.

Take two points on each side of a nonempty monochromatic rectangle.
Adding the four values cancels the local functions and gives
\[
  \pi\big((z_U-z'_U)^{\mathsf T}M[U,V](z_V-z'_V)\big)=0 .
\]
This is the four-point argument of~\cite[proof of Theorem 6]{brs}
and~\cite[Lemma 27]{bjs}. The binary spans of differences of the field
projections are orthogonal for a pairing of rank \(ds\). Their dimensions
sum to at most \(d(|U|+|V|)-ds\), since a left space of dimension \(a\)
induces at least \(a-(d|U|-ds)\) independent constraints on the right.
Each projection lies in a translate of its difference span. Thus their
product has density at most \(q^{-s}\).

For fixed field coordinates on either side, one point of the opposite
side determines the parity of the flags. This costs an additional
factor two on each side. Finally each output has density \(1/2\)
in every slice, by a free flag.
\end{proof}

\subsection{One pair of sets, many possible cuts}

Consider a nondeterministic BP for a Boolean function \(f\).
The \emph{word} of a computation lists the variables queried in order.
For TEP we first fix the matrices and restrict the leaf values as in
Section~\ref{sec:table}, so \(f=g\). We omit matrix queries from the
word but keep them on the path. Their answers are fixed throughout.
Choose a pair \(p=(U,V)\) of disjoint nonempty sets of variables.
Write \(Z\) for the remaining variables.
Erase the letters of \(Z\) and replace each remaining letter by its
side, \(U\) or \(V\). We say that \(p\) is \emph{separated with \(b\)
cuts} if the resulting sequence changes sides at most \(b\) times.
Write \(e_p(w)\) for the indicator of this event on a word \(w\), with
\(b\) understood. Equivalently the word splits into at most \(b+1\)
intervals, no one of which meets both sides. This is interval separation
in the sense of~\cite[Definitions 1--2]{raz}.

For example, take \(U=\{1,3\}\), \(V=\{2,4\}\). The two occurrences
of \(5\) below need not stay together. We may fix its value when
we exchange pieces of computations.
\begin{equation}\label{eq:switchword}
  \underbrace{\redpart{1\,3}\,5}_{U}\ 
  \overset{v_1}{\big|}\ 
  \underbrace{\bluepart{2\,4}}_{V}\ 
  \overset{v_2}{\big|}\ 
  \underbrace{\redpart{1\,3}\,5}_{U}\ 
  \overset{v_3}{\big|}\ 
  \underbrace{\bluepart{2\,4}}_{V}
  \qquad\longrightarrow\qquad (U,v_1,v_2,v_3).
\end{equation}

A set \(R\) is a \(p\)-\emph{pseudo-rectangle} if for each fixed
assignment to \(Z\) its slice is a Cartesian product on \(U,V\)
as in~\cite[\S2.1]{bjs}. The factors may depend on that assignment.
Call it accepting if \(R\subseteq f^{-1}(1)\).

\begin{lemma}[Recording switches]\label{lem:record}
Fix \(p\) and \(b\ge1\). In a correct nondeterministic program of
size \(S\), the inputs admitting a consistent accepting path whose
word separates \(p\) with \(b\) cuts are covered by at most \(2S^b\)
accepting \(p\)-pseudo-rectangles.
\end{lemma}
\begin{proof}
Record the starting side, using \(U\) for an empty projection,
and the state just before the first query on each new side.
Fill unused positions in the \(b\)-tuple with the accepting
sink. A switch state is always a query state, so this padding can
be recognized. The record in~\eqref{eq:switchword} gives the example
with three switches.

Consider two accepting paths with the same record and the same values
on \(Z\). Use every \(U\)-piece of the first path and every \(V\)-piece
of the second. The recorded states are the endpoints at which these
pieces join. Each noninitial piece begins with the recorded query on
the new side. Queries to \(Z\) agree, and all queries to any one
variable from \(U\cup V\) get their answers from just one path.
The resulting path is consistent on the crossed input. It has the
same record. With no switch, the whole path uses at most its starting
side and \(Z\), and the conclusion still holds.

Thus the inputs admitting a given record form an accepting
pseudo-rectangle. Different records may cover the same input.
The spliced path is accepting and consistent, which suffices by
correctness of the program.
\end{proof}

\subsection{Why density matters}\label{sec:density}

A path may determine the pair \(p\) that works for it. Recording this
pair together with the switch states would be expensive. For instance,
listing \(m\) leaves individually costs \(mh\) bits, already comparable
to the lower bound we seek when \(m\asymp h\asymp\log k\).
Instead we ask for a distribution on pairs that works with some
probability for \emph{every} allowed word.

\begin{lemma}[Sample a pair, then record the switches]\label{lem:transfer}
Fix an integer \(b\ge1\) and a nondeterministic BP of size \(S\)
computing \(g\) in~\eqref{eq:hard}. Let \(\word\) contain the word of
at least one consistent accepting path for each yes input.
Suppose a distribution \(\nu\) on pairs \(p=(U,V)\) satisfies
\begin{enumerate}
\setlength{\itemsep}{1pt}\setlength{\parsep}{0pt}
\item For every \(w\in\word\), \(\Pr_{p\sim\nu}[e_p(w)=1]\ge\delta\).
\item For every \(p\) in the support of \(\nu\),
\(\rk_{\F_q} M[U,V]\ge s\).
\end{enumerate}
Then
\begin{equation}\label{eq:transfer}
                 S^b\ \ge\ \delta q^s .
\end{equation}
\end{lemma}
\begin{proof}
Choose one such path with word \(w_x\) for each yes input \(x\).
Let \(\mu\) be uniform on the yes inputs. Form the incidence matrix
with rows \(x\), columns \(p\), and entries \(e_p(w_x)\). Counting
its weighted ones first by rows and then by columns gives
\[
 \delta\ \le\ \sum_x\mu(x)\sum_p\nu(p)e_p(w_x)
       \ =\ \sum_p\nu(p)\,\Pr_{x\sim\mu}[e_p(w_x)=1].
\]
Thus a single pair works for at least a fraction \(\delta\) of the
yes inputs. By Lemma~\ref{lem:record} at most \(2S^b\) accepting
pseudo-rectangles for this pair cover those inputs. Fixing all
variables outside the pair turns each such set into a rectangle.
By Lemma~\ref{lem:area} it contains at most a fraction \(1/(2q^s)\)
of the yes inputs in each slice, hence also overall.
Consequently \(\delta\le 2S^b/(2q^s)\).
\end{proof}

\par\medskip{\centering
\small
\begin{tabular}{@{}lccc@{}}
\toprule
Word of the chosen path & \(12\mid34\) & \(13\mid24\) & \(14\mid23\) \\
\midrule
\(1\,1\,2\,2\,4\,3\,3\,4\)&\(\rone\)&\(\rone\)&0\\
\(1\,1\,2\,2\,3\,4\,4\,3\)&\(\rone\)&0&\(\rone\)\\
\(1\,1\,3\,2\,3\,2\,4\,4\)&0&\(\rone\)&\(\rone\)\\
\bottomrule
\end{tabular}
\par}\medskip
For this illustrative set of three words, take \(b=3\) and the three
displayed splits with equal probability. Each word has two successful
splits. Thus for any weighting of the rows some split succeeds on at
least two thirds of their weight. This incidence matrix records which
pairs work on which paths. The coefficient matrix \(M[U,V]\) is used
only after a pair has been fixed, to bound the mass of an individual
rectangle. No single rectangle has to account for all the successful
inputs.

\par\smallskip\noindent\textbf{The task for tree evaluation.}\enspace
We will achieve \(b=2r-1\), \(\delta\ge 2^{-O(h)}\) and
\(s=\Omega(h/(r2^r))\) when \(h\) and \(\log k\) are sufficiently large
compared with \(r2^r\). The first two estimates concern the query order.
The third concerns the locations of the leaves in the tree. The next section
builds the connection between the two orders.

\section[Alternating sibling subtrees]{A combinatorial lemma on words on the leaves}\label{sec:word}

The order of the queries and the order of the leaves in the tree
are unrelated. We need a single coloring of the query word that
exhibits a long alternating sequence in the tree. In this section
we work only with lists of leaf indices.

\subsection{Statement and example}

A \emph{spine} is a root-to-leaf path. At its vertex of depth
\(\ell\), \(0\le\ell<h\), let \(\mathcal T_\ell\) be the subtree rooted at
the child off the spine. These subtrees are disjoint. A leaf in
\(\mathcal T_\ell\) and one in \(\mathcal T_j\) for \(j>\ell\) meet at depth \(\ell\).
This last observation will be responsible for triangularity.

Call a leaf \emph{eligible} if it occurs at most \(r\) times in the
word. In a word of length at most \(rn\), at least \(n/(r+1)\)
leaves are eligible, since each other leaf costs at least \(r+1\)
letters.

\begin{lemma}[Alternating sibling subtrees]\label{lem:word}
Let \(r\ge1\) be an integer and let \(w\) be a word of length at most
\(rn\) on the \(n=2^h\) leaves. Put
\[
 F=2^{r-1},\qquad R=r(20F+2),\qquad J=R+\log(r+1),
 \qquad\gamma=2^{-20F-100J}.
\]
If \(h\ge 10J\), there is a coloring of the word into at most \(2r\) consecutive
monochromatic intervals so that the following holds. There are a
spine and \(t=\lfloor h/(16rF)\rfloor\) depths \(\ell_0<\cdots<\ell_{t-1}\)
such that for each \(0\le i<t\) at least a fraction \(\gamma\) of the
leaves in \(\mathcal T_{\ell_i}\) are eligible and have all occurrences
red for even \(i\) and blue for odd \(i\).
\end{lemma}

Leaves absent from the word satisfy either color requirement.
The fraction is relative to \emph{all} leaves in the sibling
subtree. The parameters satisfy
\(t=\Omega(h/(r2^r))\) and \(\log(1/\gamma)=O(r2^r)\) for sufficiently
large \(h/(r2^r)\). The product \(t\log(1/\gamma)=O(h)\) will control
the cost of sampling.

\begin{rofigure}
\begin{tikzpicture}[ro]
 \draw[trunk] (30,10)--(70,44)--(110,78)--(150,112);
 \foreach \x/\y/\i/\col in {30/10/0/redleaf,70/44/1/blueleaf,110/78/2/redleaf}{
   \fill[accent] (\x,\y) circle(2.5pt);
   \draw[edge] (\x,\y)--(\x-15,\y+19);
   \puretree{\x-15}{\y+19}{\col}{\(y_{\i}\)}
   \node[anchor=west,micro] at (\x+5,\y) {\(\ell_{\i}\)};
 }
 \node[selectv] at (150,112) {\(X\)};
 \draw[hair] (184,0)--(184,126);
 \node[anchor=west,tag] at (197,8) {Two occurrences per leaf};
 \node[anchor=west,font=\normalsize] at (197,34)
 {\(\redpart{y_0\,y_2\,X}\ \big|\ \bluepart{y_1}\ \big\Vert\
       \bluepart{y_1\,X}\ \big|\ \redpart{y_0\,y_2}\)};
 \node[anchor=west] at (197,60) {\(\sigma(X,y_0)=\sigma(X,y_2)=(-,+)\)};
 \node[anchor=west] at (197,80) {\(\sigma(X,y_1)=(+,-)\)};
 \node[anchor=west,micro] at (197,103) {Each sign locates a query relative to};
 \node[anchor=west,micro] at (197,116) {the corresponding occurrence of \(X\).};
\end{tikzpicture}
\caption{Two orders in a local example with \(r=2\). The spine displays a
red--blue--red sequence of witnesses. On the right the double bar
separates first from second occurrences, and the single bars follow
the two occurrences of \(X\). Each \(y_i\) gets one color throughout.
The colors of \(X\) are immaterial.}\label{fig:spine}
\end{rofigure}

\subsection{Strategy of the proof}

For the word in Figure~\ref{fig:spine}, deciding whether a query is
before or after the corresponding occurrence of \(X\) suffices to color
it. In a general word, the first and second occurrences can interleave.
We deal with this difficulty by refining the set of possible \(X\)'s
until occurrences fall in groups that are easy to compare.

The second difficulty is to force alternation. For each opposite pair
\(\{\sigma,-\sigma\}\) of comparison vectors, remember one orientation.
Whenever many leaves across the next branch exhibit the other
orientation, flip that choice. Repeated flips of one pair give exactly
the alternation we need. The key is that \emph{if flips are rare, one can
predict the next bit of the spine address too well}. An entropy bound
makes this precise. We call these changes of stored orientations
\emph{flips} to distinguish them from the switches in the query word
in Section~\ref{sec:general}.

\subsection{Refinement and comparison}\label{sec:refinement}

Append dummy occurrences in a fixed order so each eligible leaf occurs
\(r\) times. Removing this suffix later preserves the color requirements.
Let \(t_1(y)<\cdots<t_r(y)\) be the positions of an eligible \(y\).
Choose \(X\) uniformly among the eligible leaves. Reveal its \(h\)-bit
address one bit at a time, with \(0\) for left and \(1\) for right.
A \emph{cell} consists of the eligible leaves consistent with the
revealed prefix and the answers to the refinement questions below.

\paragraph{Marking gaps.}
A gap of index \(i\) for \(y\) is the open interval between
\(t_i(y)\) and \(t_{i+1}(y)\). Start with all eligible leaves and
no marked gaps. At depth \(\ell\) restrict the current cell to the
already revealed prefix of length \(\ell\). Set \(\xi=2^{-20F}\).
If some unmarked index \(i\) admits a half-integer cut lying in the
gap of index \(i\) for at least a fraction \(\xi\) of the cell, ask
whether this cut lies in that gap for \(X\). Restrict the cell to the
answer class. On a yes answer mark \(i\) and keep the cut permanently.
Repeat until no question is possible, with deterministic tie breaking.
Each no answer strictly shrinks the cell. There are at most \(r-1\)
yes answers over the entire traversal. Write \(C_\ell\) for the cell
when the questions at depth \(\ell\) finish, just before the next
address bit is revealed.

\paragraph{Cost of refinement.}
Conditioned on the prefix and refinement answers, \(X\) is uniform in
its cell. A question with conditional yes probability \(a\ge\xi\)
has binary entropy \(\hh(a)\le a(\log(1/\xi)+2)\).
Weight each question by the probability of reaching it. The weighted
sum of the \(a\)'s is the expected number of yes answers, at most \(r-1\).
Thus the entropy cost of all refinement answers, interleaved with address
bits, is at most \((r-1)(20F+2)\le R\). The decision to stop asking
depends only on the previous answers and prefix, so it costs no extra bit.

In particular,
\begin{equation}\label{eq:cell}
           \E\log\frac{2^{h-\ell}}{|C_\ell|}\le J .
\end{equation}
Indeed \(X\) has entropy at least \(h-\log(r+1)\).
The prefix and answers so far cost at most \(\ell+R\) bits of entropy,
and the remaining entropy is \(\E\log|C_\ell|\). Call the cell
\emph{small} when \(|C_\ell|<2^{-100J}2^{h-\ell}\).
The ratio in~\eqref{eq:cell} is at least one, so Markov's inequality
bounds the probability of a small cell by \(1/100\) at each depth.

\paragraph{Most pairs are comparable.}
The marked cuts partition the word into time windows. Since each marked
cut works for every member of the cell, the same consecutive group of
occurrence indices lies in a given window for every such member.
Two distinct leaves in \(C=C_\ell\) are \emph{comparable} if within
every window their spans from first to last occurrence are disjoint.
We claim
\begin{equation}\label{eq:badpairs}
  \#\{(x,y)\in C^2:x\ne y,\ x,y\text{ incomparable}\}
                      \le 2r\xi |C|^2 .
\end{equation}
If two spans intersect, the start of one lies in an unmarked gap of
the other. Fix the index of that gap and the leaf whose span
starts inside it. Its start in the relevant window is determined.
The half-integer cut immediately after this position lies in the
specified gap for fewer than \(\xi|C|\) leaves, by the stopping
rule. Sum over the two orientations, the starting leaf and fewer
than \(r\) gap indices. This proves~\eqref{eq:badpairs}, even if one
long span meets many shorter ones.

For comparable \(x,y\), set
\[
 \sigma(x,y)=\big(\operatorname{sign}(t_i(y)-t_i(x))\big)_{i=1}^r
                \in\{-,+\}^r.
\]
The vector is constant on each group. Exchanging \(x,y\) negates
every sign, giving \(F=2^{r-1}\) pairs of opposite vectors.

\subsection{Predicting the next branch}\label{sec:prediction}

An \emph{orientation profile} \(P\) chooses one vector from each of the
\(F\) opposite pairs. Start with the same profile for every \(X\).
The profile has no effect on the refinement questions.

\paragraph{The flip rule.}
Do nothing in a small cell. Otherwise, before revealing the next
address bit of \(X\), look for a vector \(\sigma\) opposite to the
current choice for its pair such that at least \(\xi|C|\) comparable
partners \(y\in C\) in the opposite child of the current vertex have
\(\sigma(X,y)=\sigma\). If possible, choose the first such pair in a
fixed order and flip its stored orientation to \(\sigma\).
This rule is applied to the actual \(X\), whose next bit is known to
the encoder. The decoder will learn about the flip separately.
The partners of a flip occupy at least a fraction
\(\xi 2^{-100J}=\gamma\) of all leaves in the sibling subtree,
since \(C\) is not small.

\paragraph{Why failure to flip predicts the next bit.}
Fix a nonsmall cell \(C\) and a possible profile \(P\) before the
flip rule. Let \(N_0,N_1\) be the members of \(C\) with that profile
that do not flip and whose next bits are respectively 0 and 1.
For any comparable \(x\in N_0,y\in N_1\), the two vectors
\(\sigma(x,y)\) and \(\sigma(y,x)\) are opposite. Exactly one of the
two disagrees with the common profile. Charge the pair to that endpoint.
An endpoint with no flip can receive fewer than \(\xi|C|\) charges for
each of the \(F\) opposite pairs. With~\eqref{eq:badpairs} this gives
\[
        |N_0|\,|N_1|\le (2r+F)\xi|C|^2 .
\]
Predict the majority bit of \(N_0\cup N_1\), breaking ties by zero.
There are at most \(\sqrt{|N_0||N_1|}\) mistakes for this profile.
Summing over the \(2^F\) possible profiles bounds the fraction of \(C\)
on which there is an error without a flip by
\[
                 2^F\sqrt{(2r+F)\xi}<1/100.
\]
We divide by the size of the whole cell. This avoids any uniformity
assumption after conditioning on the profile. Use an arbitrary
prediction in small cells. The unconditional probability of an error
without a flip at each depth is at most \(1/50\).

\paragraph{Counting the information in the address.}
The decoder knows the word. Given the prefix, the refinement answers
and \(P\), it can compute the two no-flip sets by trying each candidate
leaf and simulating its history. Let \(\rho h\) be the expected
number of flips. The following information reconstructs \(X\), level by
level. The entries are entropy upper bounds in bits.
\par\medskip{\centering
\small
\begin{tabular}{@{}ll@{}}
\toprule
Information revealed & Total cost \\
\midrule
Answers to refinement questions & \(R\)\\
One flip indicator per depth & \(h\hh(\rho)\)\\
On a flip, pair index and next bit & \((\log F+1)\rho h=r\rho h\)\\
Prediction error bit, set to zero on flips & \(h\hh(1/50)\)\\
\bottomrule
\end{tabular}
\par}\medskip
Indeed the index of a flipped pair specifies the new orientation
because the old one is known. On all other levels the error bit
corrects the predicted address bit. By the chain rule, revealing
earlier flips and errors can only decrease the average conditional
entropy of the refinement answers given the prefix and prior answers.
Concavity of binary entropy gives the two indicator bounds. Hence
\[
 h-\log(r+1)\ \le\
 R+h\hh(\rho)+r\rho h+h\hh(1/50) .
\]
If \(\rho\le1/(16r)\), division by \(h\) gives
\(1\le 1/10+\hh(1/16)+1/16+\hh(1/50)<1\).
Some \(X\) therefore makes at least \(h/(16r)\) flips.

\subsection{Turning flips into intervals}\label{sec:intervals}

\begin{proof}[Conclusion of Lemma~\ref{lem:word}]
By pigeonholing the flips among the \(F\) opposite pairs, one pair
flips at least \(t=\lfloor h/(16rF)\rfloor\) times. Keep the first \(t\)
depths at which it flips. Its successive new orientations alternate
between some \(\sigma\) and \(-\sigma\). Use the final marked cuts
and also cut immediately after each occurrence of \(X\). There are
at most \((r-1)+r\) cuts, hence at most \(2r\) intervals.

Each final group is contained in a group present at the first selected
flip, so \(\sigma\) is constant on it. In the corresponding window,
if the sign is minus, color the piece up to the first occurrence of
\(X\) red and the piece after the last occurrence blue. Reverse these
colors for a plus sign. Intermediate pieces may have either color.

Why does a later refinement preserve an earlier witness? Consider a
partner \(y\) of a selected flip. In each window at that flip, all
occurrences of \(y\) in the window precede the first \(X\) there or
follow the last \(X\), by comparability. Every later marked cut inside
the window lies between two occurrences of \(X\). Thus the occurrences
of \(y\) remain in the first or last piece, respectively, where the
sign is unchanged. This holds even if \(y\) has left the cell.

Consequently all occurrences of \(y\) are red for orientation \(\sigma\)
and blue for \(-\sigma\). The argument applies to every partner of
each selected flip, preserving the fraction \(\gamma\). Removing the
dummy suffix gives the required coloring of the original word.
\end{proof}

\section[Proof of the main theorem]{Proof of the main theorem}\label{sec:cuts}

We use~\eqref{eq:hard} with the second choice of coefficients from
Section~\ref{sec:overview}. Put \(d=\lfloor\log k\rfloor-1\) and
\(q=2^d\) for \(k\ge4\). With \(\lambda_0,\ldots,\lambda_{q-1}\)
an enumeration of \(\F_q\), take \(c_j=\lambda_{j\bmod q}\).
The selected depths need not be consecutive. The period \(q\)
bounds the number of times two successive selected depths can
carry the same coefficient.

\subsection{A triangular matrix along a spine}\label{sec:quad}

We now read the alternating sequence from Lemma~\ref{lem:word}
in order of depth. Denote the leaf chosen in the sibling subtree
\(\mathcal T_{\ell_i}\) by \(y_i\). For \(i<j\), the path to \(y_i\)
leaves the spine at depth \(\ell_i\), while the path to \(y_j\)
continues along it. Their coefficient is therefore \(c_{\ell_i}\).

\begin{rofigure}
\begin{tikzpicture}[ro,>=Stealth]
  \draw[trunk,->] (12,29)--(426,29);
  \foreach \i in {0,...,6}{
    \pgfmathtruncatemacro{\pos}{36+58*\i}
    \draw[edge] (\pos,29)--(\pos,56);
    \fill[accent] (\pos,29) circle(2.4pt);
    \node at (\pos,14) {\(\ell_{\i}\)};
    \ifodd\i
      \node[bluetip] at (\pos,57) {\(y_{\i}\)};
      \node[micro,text=blueleaf] at (\pos,78) {row \(\the\numexpr(\i+1)/2\relax\)};
    \else
      \node[redtip] at (\pos,57) {\(y_{\i}\)};
      \node[micro,text=redleaf] at (\pos,78) {column \(\the\numexpr\i/2\relax\)};
    \fi
  }
\end{tikzpicture}
\caption{Seven leaves in order along a spine. Each vertical segment
represents the path into a different sibling subtree. The entry for
row \(2\) and column \(1\) is \(c_{\ell_2}\), since \(y_2\) branches
off before \(y_3\).}\label{fig:seven}
\end{rofigure}

\begin{lemma}[Rank of an alternating selection]\label{lem:rk}
Pick one leaf at each of \(2L+1\) increasing sibling depths
\(\ell_0<\cdots<\ell_{2L}\) along a spine. Put the even-indexed leaves
in \(U\) and the odd-indexed leaves in \(V\). For arbitrary coefficients,
\[
 \rk_{\F_q}M[U,V]\ \ge\
 \#\{1\le j\le L:c_{\ell_{2j-2}}\ne c_{\ell_{2j-1}}\}.
\]
For the cycle of period \(q\), this rank is at least \(L-h/q\).
\end{lemma}
\begin{proof}
Work with \(M[V,U]=M[U,V]^{\mathsf T}\), which has the same rank.
Write \(u_i=c_{\ell_i}\). Row \(i\) corresponds to \(y_{2i-1}\) and column
\(j\) to \(y_{2j}\), so the entry is \(u_{\min(2i-1,2j)}\) for
\(1\le i\le L\) and \(0\le j\le L\). Taking consecutive column differences
cannot increase rank. In characteristic two these differences are sums.
For \(L=3\), Figure~\ref{fig:seven} gives the following calculation.
\[
 \begin{pmatrix}
 u_0&u_1&u_1&u_1\\
 u_0&u_2&u_3&u_3\\
 u_0&u_2&u_4&u_5
 \end{pmatrix}
 \quad\longmapsto\quad
 \begin{pmatrix}
 \textcolor{accent}{u_0+u_1}&0&0\\
 u_0+u_2&\textcolor{accent}{u_2+u_3}&0\\
 u_0+u_2&u_2+u_4&\textcolor{accent}{u_4+u_5}
 \end{pmatrix}.
\]
In general columns \(j-1,j\) agree in every row \(i<j\). The diagonal
entry in row \(j\) is \(u_{2j-2}+u_{2j-1}\). Keeping the rows and columns
of the nonzero diagonal gives a nonsingular minor of the transformed
matrix. Under the cyclic choice, a zero requires
\(\ell_{2j-1}-\ell_{2j-2}\ge q\). The gaps are disjoint and their
total length is less than \(h\), so at most \(h/q\) diagonal entries vanish.
\end{proof}

This is the same cancellation used at a unary change in
Section~\ref{sec:thirdrank}. Two leaves in a deeper subtree have
identical interactions with leaves that branched off earlier.

\subsection{A distribution independent of the computation}\label{sec:sampler}

We have two requirements for the distribution in
Lemma~\ref{lem:transfer}. The rank bound must hold for \emph{every}
sampled pair. For separation, each word need only succeed with
probability \(\delta\). The order of the sampled leaves along a spine
will guarantee the first property, and their density in the sibling
subtrees will guarantee the second.

\begin{proof}[Proof of Theorem~\ref{thm:main}]
Every leaf and every root matrix entry can change the answer to
the question whether the root has value \(1\). For a leaf, choose
matrices along its path that copy the value of the appropriate
child. For a root entry, fix the child values to select that entry.
Thus \(S\ge n+k^2\), giving
\(\log S=\Omega(h+\log k)\). Put \(F=2^{r-1}\). It suffices to treat
\(k\ge4\) and \(h,d\ge C rF\) for a sufficiently large absolute constant
\(C\). Otherwise \(h\log k/(r^2 2^r)=O(h+\log k)\).
Since \(J=O(rF)\), this choice of \(C\) ensures \(h\ge10J\).

Fix the matrices as above and restrict each leaf value to \(D\).
Take \(t,\gamma\) from Lemma~\ref{lem:word} and put
\(L=\lfloor(t-1)/2\rfloor\). Sample the following objects without
seeing the branching program or the word.
\begin{enumerate}
\setlength{\itemsep}{1pt}
\item Pick a uniform leaf to specify the spine.
\item Pick a uniform \(t\)-element subset of \(\{0,\ldots,h-1\}\) and list
its depths in increasing order.
\item Independently pick one uniform leaf in each corresponding sibling
subtree. Keep the first \(2L+1\) leaves, placing them alternately in
\(U\) and \(V\).
\end{enumerate}

Fix any query word of length at most \(rn\). Lemma~\ref{lem:word} supplies
at least one suitable spine and one list of depths. Conditional on this
choice, all \(t\) independent draws hit witnesses of their prescribed
colors with probability at least \(\gamma^t\). Then at most \(b=2r-1\)
cuts separate the two sides. The success probability is at least
\begin{equation}\label{eq:sample}
  \delta=2^{-h}\binom ht^{-1}\gamma^t\ge 2^{-O(h)} .
\end{equation}
Indeed \(\binom ht\le2^h\), and \(t\log(1/\gamma)=O(h)\) with an
absolute constant. This is where the density in Lemma~\ref{lem:word}
is needed. Specifying a particular leaf at every depth could instead
lose a factor as small as \(2^{-\Theta(ht)}\).

By Lemma~\ref{lem:rk} \emph{every} sampled pair has rank at least
\(L-h/q\), regardless of which words it separates. Apply
Lemma~\ref{lem:transfer} with \(\word\) the set of words of length at
most \(rn\) on the leaves. The path bound ensures that every yes
input has an accepting word in \(\word\). We obtain
\[
 S^{2r-1}\ \ge\ \delta q^{L-h/q},
 \qquad
 (2r-1)\log S\ \ge\ d(L-h/q)-O(h).
\]
Since \(L=\Omega(h/(rF))\) and \(q=2^d\), increasing \(C\) if necessary
ensures \(h/q\le L/2\) and bounds the \(O(h)\) loss by \(dL/4\).
Dividing by \(2r-1\) and using \(d=\Theta(\log k)\) yields
\(\log S=\Omega(h\log k/(r^2 2^r))\). Together with the elementary
bound this proves~\eqref{eq:main}. A syntactic read-\(r\) BP
queries each of the \(n\) leaves at most \(r\) times on every path.
For fixed \(r\), exponentiating gives the stated
\(k^{\Omega_r(h)}\) lower bound.
\end{proof}

\par\smallskip\noindent\textbf{What has to be shared.}\enspace
The spine, depths and leaves used to certify the success probability
may depend on the word. Lemma~\ref{lem:transfer} fixes a single pair
of sets for many inputs. The switch positions can still differ from
path to path. We record the starting side and at most \(2r-1\) switch
states. This gives at most \(2S^{2r-1}\) records without listing the
selected leaves.

\clearpage
\pdfbookmark[1]{Declaration of AI usage}{ai-usage}
\section*{Declaration of AI usage}
The argument and writing in this work were developed with AI tools. Some of the proofs have been checked by the author. The present version is subject to a possible future revision.

\renewcommand{\refname}{References}
\markboth{References}{}
\pdfbookmark[1]{References}{bibliography}
\begingroup
\small\raggedright
\bibliographystyle{plain}
\bibliography{readk}
\endgroup
\end{document}